\documentclass[12pt,a4paper]{article}
\usepackage[margin=25mm]{geometry}
\usepackage[T1]{fontenc}
\usepackage{lmodern}
\usepackage{graphicx}
\usepackage{amsmath,amssymb}
\usepackage{booktabs}
\usepackage[dvipsnames]{xcolor}
\usepackage{xspace}
\usepackage{caption,subcaption}
\usepackage[numbers,sort&compress]{natbib}
\usepackage{todonotes}
\usepackage[hidelinks]{hyperref}
\title{Generative AI Synthesizes Pathology-Preserving Cerebral Angiography Sequences for Downstream Clinical Applications}

\author{\parbox{\textwidth}{\centering
Qiwen Xu\textsuperscript{1,2,5},
Holger Wenz\textsuperscript{1,3},
Johann Fontana\textsuperscript{1,4},\\
Andreas Bender\textsuperscript{2,5,\textdagger},
David R\"ugamer\textsuperscript{2,5,\textdagger},
M\'at\'e E. Maros\textsuperscript{1,3,*,\textdagger}\\[1em]
\small
\textsuperscript{1}Department of Biomedical Informatics (DBMI), Medical Faculty Mannheim, Heidelberg University, Mannheim, Germany\\[0.4em]
\textsuperscript{2}Department of Statistics, LMU Munich, Munich, Germany\\[0.4em]
\textsuperscript{3}Clinic for Diagnostic and Interventional Neuroradiology, Medical Faculty Mannheim, Heidelberg University, Mannheim, Germany\\[0.4em]
\textsuperscript{4}Department of Anesthesiology and Intensive Care Medicine, BG Trauma Center Tuebingen, Tuebingen, Germany\\[0.4em]
\textsuperscript{5}Munich Center for Machine Learning (MCML), Munich, Germany\\[0.8em]
\textsuperscript{*}Corresponding author: \href{mailto:maros@uni-heidelberg.de}{\nolinkurl{maros@uni-heidelberg.de}}\\[0.4em]
Qiwen Xu: \href{mailto:qiwen.xu@stat.uni-muenchen.de}{\nolinkurl{qiwen.xu@stat.uni-muenchen.de}}\\
Andreas Bender: \href{mailto:andreas.bender@stat.uni-muenchen.de}{\nolinkurl{andreas.bender@stat.uni-muenchen.de}}\\
David R\"ugamer: \href{mailto:david.ruegamer@stat.uni-muenchen.de}{\nolinkurl{david.ruegamer@stat.uni-muenchen.de}}\\[0.6em]
\textsuperscript{\textdagger}Andreas Bender, David R\"ugamer, and M\'at\'e E. Maros contributed equally to this work.
}}
\date{}
\begin{document}
\maketitle
\begin{abstract}

Digital subtraction angiography (DSA) is the gold-standard modality for precise vascular diagnosis and treatment by visualizing contrast propagation through cerebral vessels. However, large-scale public DSA datasets are lacking, limiting the development and evaluation of data-driven methods. This work presents the first framework for fully synthetic temporal cerebral DSA generation. The proposed flow-aware latent diffusion model, trained on 9,642 DSA sequences, introduces content--motion factorization to disentangle static vascular anatomy from dynamic contrast propagation. A flow-based motion mechanism realizes the dynamic component, promoting coherent contrast evolution while preserving anatomical structure. Evaluation on clinical DSAs using quantitative metrics and multi-expert blinded ratings demonstrates clinically plausible and temporally coherent DSA sequence synthesis while preserving pathologies and implants. Downstream external evaluation on a public DSA benchmark shows that fully synthetic sequences can closely substitute real, unlabeled data for semi-supervised vessel segmentation, suggesting useful synthetic training data with reduced reliance on patient-level acquisitions and potential downstream utility.

\vspace{2mm}

\noindent\textbf{Keywords:} digital subtraction angiography, generative artificial intelligence, diffusion models, synthetic medical data, privacy-preserving data sharing

\end{abstract}

\section{Introduction}
Digital subtraction angiography (DSA) is a key imaging modality for the diagnosis and treatment of cerebrovascular diseases, providing high-resolution visualization of contrast agent propagation through the vascular system~\cite{brody1982digital,Shaban2021}. Temporal DSA sequences capture vascular filling and washout patterns, making them valuable for clinical assessment and the development of data-driven vessel-analysis methods. However, DSA acquisition is costly, involves ionizing radiation, and is subject to privacy constraints that limit data sharing~\cite{Xu2026}. Publicly available DSA datasets such as DIAS~\cite{dias} and DSCA~\cite{zhang2025dsca} cohorts contain only on the order of hundreds of sequences. This limited data availability motivated the development of privacy-preserving, synthetic temporal DSA generation using generative artificial intelligence, as a source of training data for downstream tasks as automated evaluation of neurointerventional procedures ~\cite{nielsen2021deep} or even for potential radiation dose reduction.

Prior generative studies in DSA and X-ray angiography have mainly addressed conditional or task-driven synthesis~\cite{Xu2026}. Pseudo-angiogram and angiography-like image generation have supported vessel segmentation, registration, and domain adaptation~\cite{hamdi2024CASGAN,ovalle-magallanes2022Improving,yu2020AFSEG}, while other approaches used image-to-image translation or predicted future frames from observed inputs~\cite{gao2019Deep, Liu2024,azizmohammadi2022Generative,kim2023diffusion}. These approaches addressed specific downstream needs but did not target complete temporal sequence generation from scratch. More recently, diffusion-based single-frame DSA synthesis~\cite{xu2026semanticallyconditioneddiffusionmodels} has demonstrated the feasibility of fully synthetic angiographic images, motivating an extension from static anatomy to temporal contrast evolution.

Diffusion models have advanced image synthesis~\cite{ho2020denoising,rombach2022high} and been extended to video using temporal modules and spatio-temporal architectures. AnimateDiff~\cite{guo2023animatediff} augments an image diffusion backbone with motion modules, while Stable Video Diffusion~\cite{videostable}, Lumiere~\cite{bartal2024lumiere}, and VideoCrafter2~\cite{chen2024videocrafter2} exploit large natural-video datasets for diverse scene generation. Temporal DSA presents a different modeling setting as training data is limited, vascular anatomy remains largely stationary, and apparent temporal variation is driven primarily by contrast propagation. These properties motivate a data-efficient temporal diffusion backbone with angiography-specific structure. Related content--motion modeling, exemplified by CMD~\cite{yu2024efficient}, represents video through shared content and compact motion rather than a full video tensor. For synthetic DSA with anatomical fidelity, an additional objective is to realize the generated dynamics in relation to a shared vascular anatomy. Differentiable warping offers a mechanism for doing so~\cite{jaderberg2015spatial,liu2017video}, with related deformation-field representations also used in medical image registration~\cite{balakrishnan2019voxelmorph}.

\begin{figure}[t]
\centering
\includegraphics[width=\linewidth]{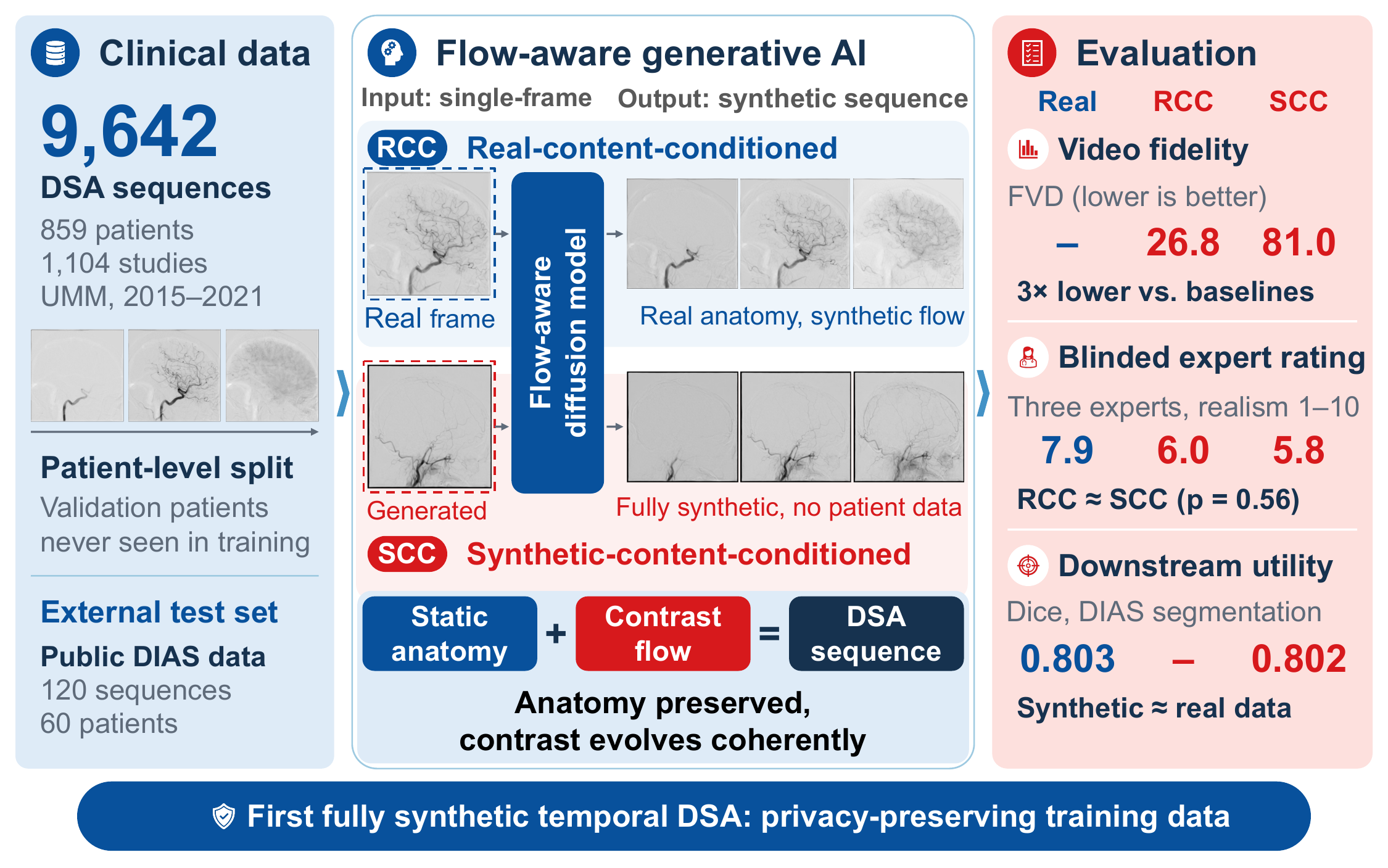}

\caption{Overview of synthetic temporal digital subtraction angiography (DSA) generation and evaluation. We developed a framework that generated temporal sequences from either a real reference frame (RCC) or a synthetic reference image (SCC). Evaluation comprised sequence fidelity, blinded expert ratings, and downstream vessel segmentation on the public DIAS dataset.}
\label{fig:fig_one}
\end{figure}

Here, we developed a flow-aware latent diffusion framework for privacy-preserving synthetic temporal cerebral DSA generation by separating shared anatomical content from temporal variation. The framework used a single DSA image as an anatomical reference to generate a temporal sequence depicting contrast passage  (\textbf{Figure~\ref{fig:fig_one}}). We trained and evaluated the framework using a clinical dataset comprising 9,642 DSA sequences and examined two scenarios according to the source of the reference image: a frame from a real DSA sequence (real-content-conditioned, RCC) or a synthetic image generated by a separate single-frame model~\cite{xu2026semanticallyconditioneddiffusionmodels} (synthetic-content-conditioned, SCC). The latter enabled fully synthetic temporal sequence generation. We assessed the generated sequences in a blinded multi-reader study. We further assessed the downstream utility of the synthetic sequences for vessel segmentation on the public DIAS dataset by comparing segmentation performance when real or synthetic DSA sequences were used as training data.

\section{Results}

\subsection{Study overview and generation settings}
The clinical cohort comprised 1{,}104 DSA studies from 859 patients (351 female; 40.9\%) examined at the Department of Neuroradiology, Medical Faculty Mannheim, Heidelberg University and University Medical Center Mannheim (UMM), between 2015 and 2021. Patients had a mean age of 56 years (SD 15.32; range: 18--91). Each study represented a clinical examination and could include multiple DSA acquisitions. Thus, the temporal generation dataset contained 9{,}642 sequences; generation performance was assessed on a patient-level held-out validation split to avoid data leakage. Additionally, a separately generated set of synthetic sequences were evaluated for downstream semi-supervised vessel segmentation on the public DIAS benchmark~\cite{dias} comprising 120 DSA series/sequences from 60 patients.

The framework separated shared vascular anatomy from temporal variation through content–motion factorization (CMF). A diffusion model generated a temporal motion representation conditioned on the anatomical reference image. Flow-based motion realization (FMR) then used this representation to transform the shared anatomical content into a temporal DSA sequence. An overview of the study is shown in \textbf{Figure~\ref{fig:fig_one}}, and the detailed model architecture is described in Methods.

We evaluated two settings according to the source of the conditioning content frame. Real-content-conditioned (RCC) generation used a frame from a real DSA sequence, allowing paired comparison with that sequence. Synthetic-content-conditioned (SCC) generation used a frame from a pretrained single-frame DSA generator~\cite{xu2026semanticallyconditioneddiffusionmodels}, producing a fully synthetic temporal sequence without a paired real reference. RCC assessed temporal generation given real anatomical content, whereas SCC assessed the combined content and temporal generation pipeline. Detailed generation and evaluation procedures are provided in Methods.

\subsection{Sequence fidelity and temporal consistency}

\begin{table}[t]
\caption{Quantitative results under RCC and SCC. ``--'' indicates not applicable for SCC due to the unpaired setting.}
\label{tab:quant_main}
\centering
\begin{tabular}{lccccc}
Setting\, & \, FVD ($\downarrow$) \, & \,SSIM $(\uparrow$)\, & \,PSNR $(\uparrow$)\, & \,LPIPS $(\downarrow$)\, & \,tLPIPS $(\downarrow$)\, \\
\hline
RCC & 26.77 & 0.894 & 28.19 & 0.131 & 0.0166 \\
SCC & 81.02 & -- & -- & -- & 0.0210 \\
\hline
\end{tabular}
\end{table}

Because temporal generation operates in the VAE latent space, we first assessed whether encoding and decoding retained the image information in real DSA sequences. Reconstruction on held-out data achieved $0.946\pm0.042$ SSIM and $36.74\pm2.75$~dB PSNR, supporting the use of this latent representation for subsequent sequence generation. This reconstruction assessment evaluates the autoencoding stage separately from the complete generation pipeline.

\begin{figure}[t]
\centering
\includegraphics[width=0.9\linewidth]{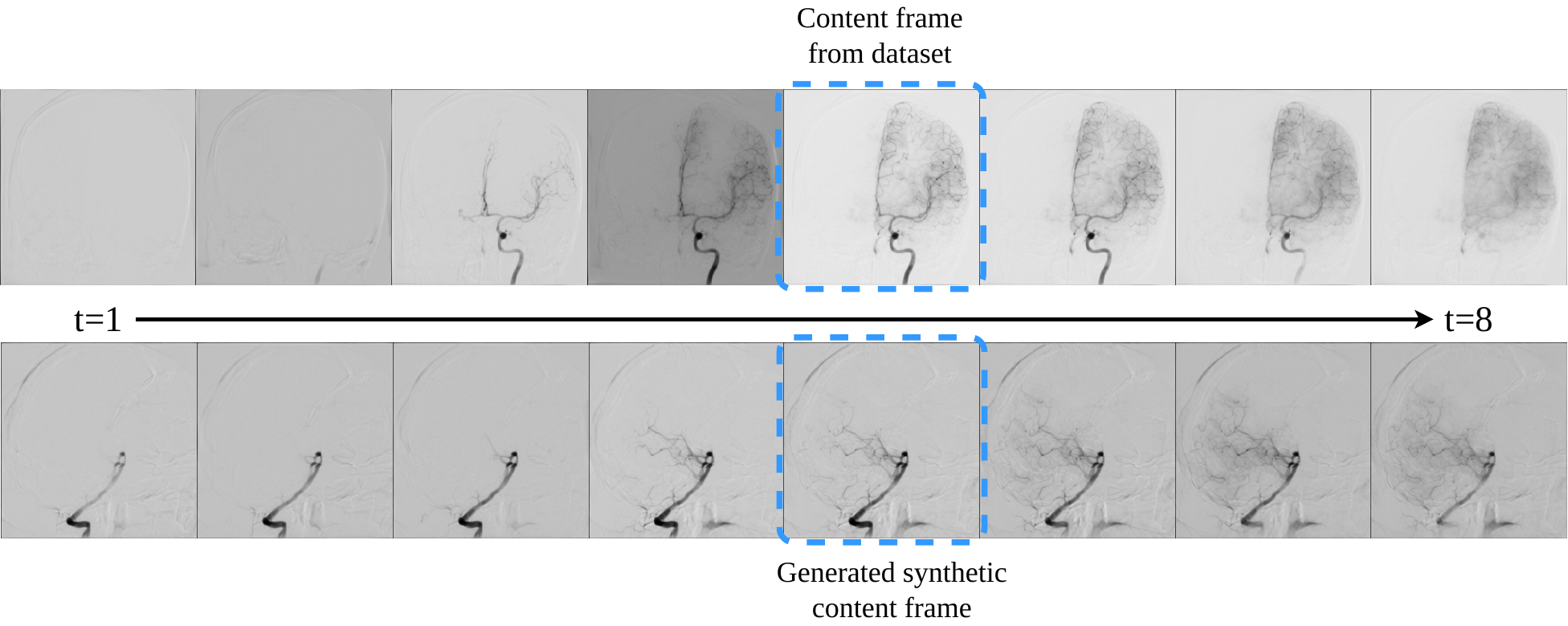}
\caption{Generated examples under RCC (top) and SCC (bottom); the dashed box marks the content frame used for conditioning (real dataset frame for RCC, synthetic frame for SCC) to generate the temporal sequence. Left-to-right: $t=1 {\rightarrow} t=8$.}
\label{fig:temp-seq}
\end{figure}

We then evaluated the complete generation pipeline under RCC and SCC. Fr\'echet Video Distance (FVD) assessed the difference between generated and real sequence distributions. Under RCC, paired frame-level fidelity was assessed using SSIM, PSNR, and Learned Perceptual Image Patch Similarity (LPIPS), a perceptual distance based on deep image features. For both settings, we also compared the mean perceptual change between consecutive frames in generated and real sequences using the statistics-level tLPIPS measure~\cite{Chu2020,Yoon2022}; a smaller value indicates a closer match in average temporal-change magnitude.

Under RCC, the model achieved an FVD of 26.77, SSIM of 0.894, PSNR of 28.19~dB, and LPIPS of 0.131 (\textbf{Table~\ref{tab:quant_main}}). Under SCC, which includes synthetic content generation, FVD was 81.02. This higher distributional discrepancy may reflect differences in anatomical content as well as temporal generation, consistent with the reported content sensitivity of FVD~\cite{Ge2024}. The statistics-level tLPIPS was 0.0166 for RCC and 0.0210 for SCC, indicating a smaller discrepancy in average temporal-change magnitude for RCC. This measure summarizes temporal variation and does not by itself establish the correctness of contrast propagation. Representative generated sequences are shown in \textbf{Figure~\ref{fig:temp-seq}}.

\begin{figure}[t]
  \centering
  \includegraphics[width=0.7\linewidth]{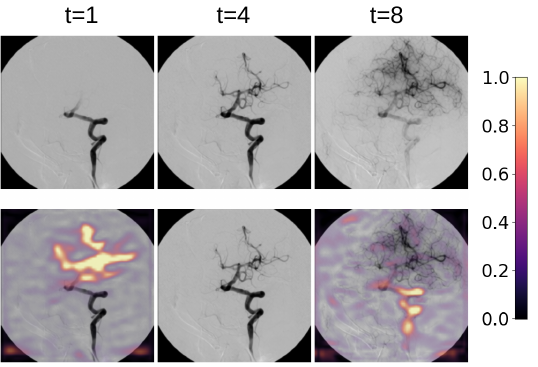}
  \caption{Learned latent flow at $t=1,4,8$. Top: generated DSA frames; bottom: normalized flow-magnitude overlays.}
   \label{fig:flow_visual}
\end{figure}

We further analyzed the unsupervised latent deformation fields predicted by FMR. The learned fields showed 65.7\% lower normalized spatial-gradient energy than spatially shuffled controls (0.207 vs.\ 0.605), with no detected non-positive Jacobians. Moreover, the top 20\% deformation-magnitude regions exhibited $1.51\times$ greater frame-to-content intensity changes in paired real DSA (95\% CI [1.44, 1.58]). Together with \textbf{Figure~\ref{fig:flow_visual}}, these results indicate spatially coherent, non-folding latent deformations that localize to real temporal DSA changes. Detailed definitions and robustness analyses are provided in Supplementary Sec.~S1 and \textbf{Table~S1}.

As an additional memorization check, nearest-neighbor retrieval between generated SCC samples and the training set found no duplicate training examples.

\begin{table}[th]
\centering
\caption{Expert Likert ratings (1--10) aggregated at the sample level (mean across 3 doctors).}
\label{tab:expert}
\setlength{\tabcolsep}{6pt}
\begin{tabular}{lcc}
Setting \quad & Mean $\pm$ Std \quad & Median [Q1, Q3] \\
\hline
Real & 7.91 $\pm$ 1.43 & 8.17 [7.0, 9.0] \\
RCC  & 6.00 $\pm$ 2.28 & 6.33 [4.1, 8.0] \\
SCC  & 5.77 $\pm$ 2.00 & 5.83 [4.1, 7.6] \\
\hline
\end{tabular}
\end{table}

\subsection{Blinded expert assessment of sequence realism}
To assess perceived sequence realism, three clinical experts rated 50 real, 50 RCC, and 50 SCC sequences in a blinded evaluation using a 1--10 scale. Ratings were averaged across the three experts for each sequence.

\textbf{Table~\ref{tab:expert}} summarizes the blinded expert evaluation. Real sequences received a mean realism rating of $7.91\pm1.43$, compared with $6.00\pm2.28$ for RCC and $5.77\pm2.00$ for SCC. Real sequences received significantly higher realism ratings than RCC and SCC sequences (Holm–Bonferroni-adjusted across three pairwise tests: $p^{}=3.8\times10^{-5}$ and $p^{}=5.3\times10^{-7}$, respectively). No statistically significant difference was detected between RCC and SCC ($p^{*}=0.56$); this comparison does not establish equivalence between the two generation settings. Inter-rater reliability, assessed via two-way random-effects ICC for average measures, was moderate (ICC(2,3) = 0.70, 95\% CI [0.61, 0.78]). Detailed statistics and expert-identified failure/additional cases are provided in Supplementary Sec.~S3, \textbf{Table~S3}, and \textbf{Figs.~S2--S3}.

\subsection{Preservation of Pathological and Device Features}

\begin{figure}[!htbp]
\centering
\begin{subfigure}[b]{0.48\linewidth}
    \centering
    \includegraphics[width=\linewidth]{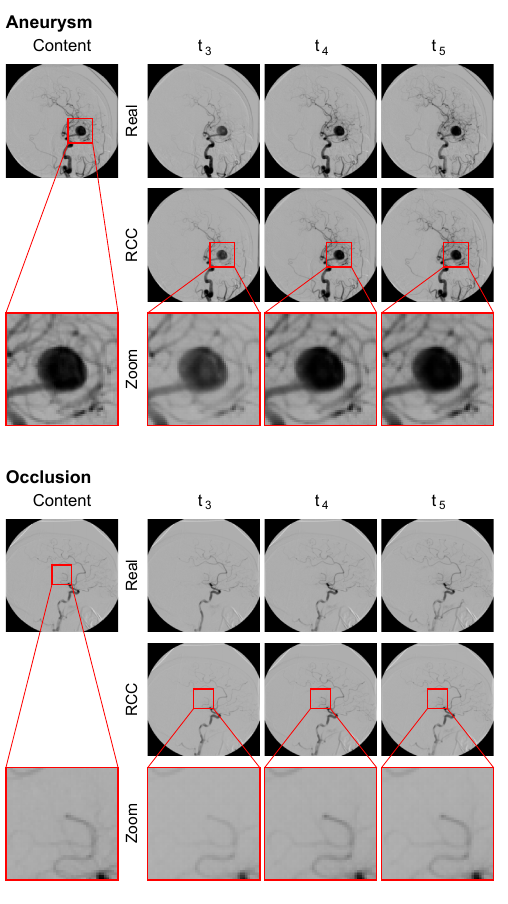}
    \caption{}
    \label{fig:pathology_a}
\end{subfigure}
\hfill %
\begin{subfigure}[b]{0.48\linewidth}
    \centering
    \includegraphics[width=\linewidth]{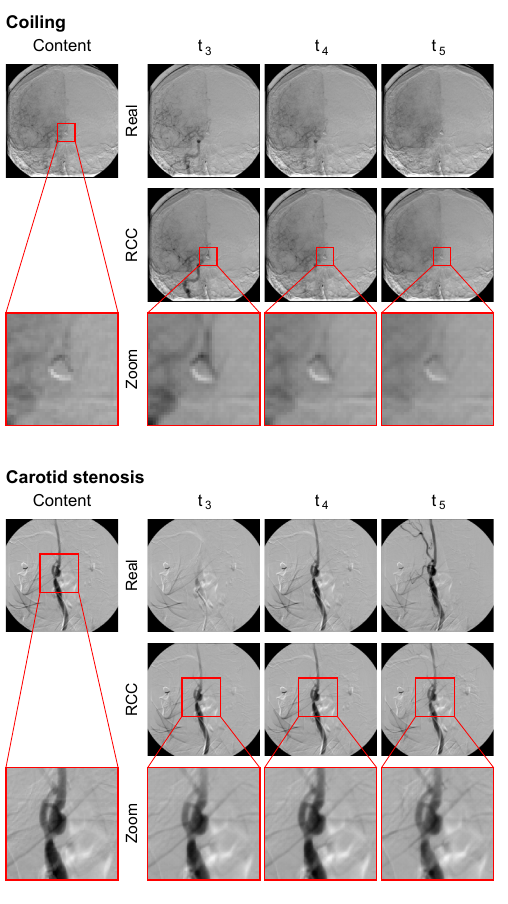}
    \caption{}
    \label{fig:pathology_b}
\end{subfigure}
\caption{Qualitative examples of pathological and interventional feature preservation under RCC. (a) Pre-treatment anatomy/pathology: aneurysm and occlusion. (b) Post-treatment/interventional findings: coiling and carotid stenosis. Each example shows the real content frame and selected frames ($t_3$--$t_5$) from the real and RCC-generated sequences. Red boxes mark regions of interest, enlarged below for the content frame and RCC outputs.}
\label{fig:pathology}
\end{figure}

RCC generation retained clinically relevant local features in selected validation examples reviewed by a neuroradiologist (\textbf{Figure~\ref{fig:pathology}}). The pre-treatment examples illustrate the preservation of aneurysm appearance and occlusion-related vessel configuration. These findings extend the qualitative assessment beyond the overall appearance of the vascular tree to focal abnormalities present in the conditioning image. The enlarged regions facilitate comparison of these features between the real content frame and the generated outputs.

The post-treatment/interventional examples illustrate the retention of coil material and carotid narrowing. Across the displayed consecutive frames, the features of interest remained identifiable alongside changes in contrast appearance. Together, these examples provide qualitative evidence that RCC generation can retain both pathological and interventional features while producing a temporal sequence. This assessment concerns feature visibility in selected examples and does not quantify the accuracy of lesion morphology or device geometry.

\begin{table}[t]
\centering
\caption{Quantitative comparison under RCC setting. The best metric across methods is indicated in \textbf{bold}.}
\label{tab:ablation}
\begin{tabular}{lccccc}
Method & \, FVD ($\downarrow$) \, & \,SSIM $(\uparrow$)\, & \,PSNR $(\uparrow$)\, & \,LPIPS $(\downarrow$)\, & \,tLPIPS $(\downarrow$)\, \\
\hline
AnimateDiff~\cite{guo2023animatediff} & \multicolumn{5}{c}{Visual collapse; metrics not meaningful} \\
2D U-Net (L1)~\cite{ronneberger2015u} & 248.52 & 0.861 & 26.84 & 0.149 & 0.0599 \\
MCVD~\cite{voleti2022mcvd} & 178.24 & 0.803 & 26.02 & 0.152 & 0.0418 \\
CMD~\cite{yu2024efficient} & 88.86 & 0.880 & 27.05 & 0.138 & 0.0301 \\
Ours w/o FMR & 98.08 & 0.881 & 26.57 & 0.141 & 0.0297 \\
Ours (CMF+FMR) & \textbf{26.77} & \textbf{0.894} & \textbf{28.19} & \textbf{0.131} & \textbf{0.0166}\\
\hline
\end{tabular}
\end{table}

\subsection{Temporal generation benchmarks and the contribution of FMR}

\begin{figure}[t]
\centering
\includegraphics[width=0.8\linewidth]{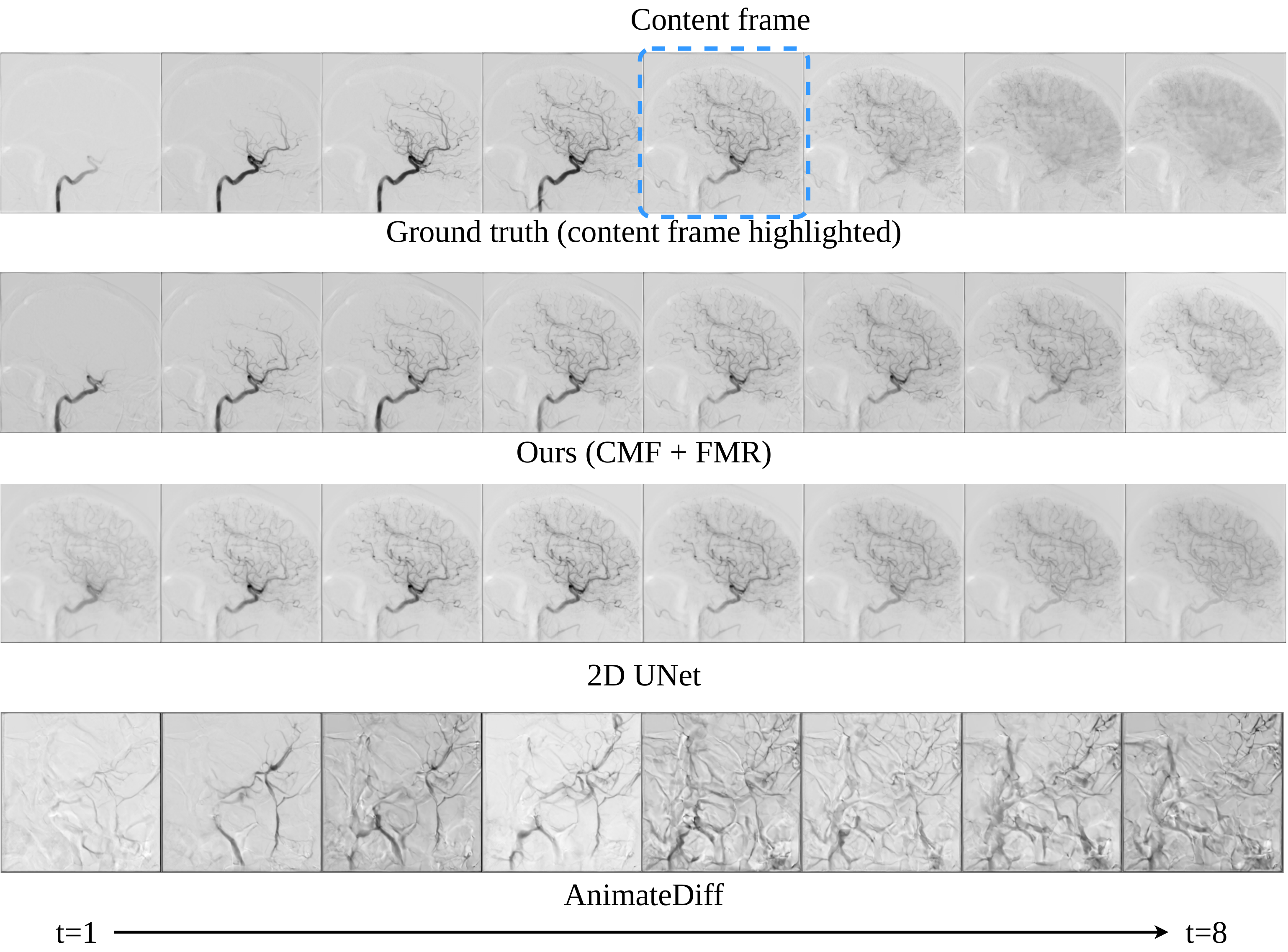}
\caption{Qualitative comparison under the RCC setting. Left-to-right: $t=1 {\rightarrow} t=8$.}
\label{fig:ablation}
\end{figure}

We compared against a simple deterministic baseline and three published temporal-generation baselines under RCC. A 2D U-Net~\cite{ronneberger2015u} directly regresses the complete eight-frame sequence from the content frame using an $L_1$ objective, providing a simple non-diffusion baseline. We also compared against MCVD~\cite{voleti2022mcvd}, AnimateDiff~\cite{guo2023animatediff}, and CMD~\cite{yu2024efficient} models. Separately, our CMF w/o FMR ablation retained the content--motion factorization but replaces flow-based warping with residual latent reconstruction, i.e., $\hat{\mathbf{z}}_t=\mathbf{z}_c+\widehat{\Delta\mathbf{z}}_t$.

\textbf{Figure~\ref{fig:ablation}} provides representative qualitative comparisons, while \textbf{Table~\ref{tab:ablation}} summarizes all external baselines and the internal ablation; additional qualitative comparisons for CMD, MCVD, and CMF w/o FMR are provided in \textbf{Supplementary Figure~S4}. The deterministic 2D U-Net largely reproduces the conditioning frame with limited temporal evolution, indicating that direct regression can preserve static anatomy but does not capture contrast dynamics. AnimateDiff instead fails to learn plausible DSA sequences, losing anatomical and clinical structure; its direct video-generation formulation must jointly model largely static vascular anatomy and temporal contrast evolution rather than exploiting their distinct structure. MCVD improves over the simple deterministic baseline but remains substantially behind our method, while CMD provides the strongest published baseline. Overall, the external baselines span deterministic regression, direct video diffusion, and content--motion generation, yet all remain clearly below our full model in temporal generation quality.

Separately, our CMF w/o FMR ablation showed weaker temporal variation and frame-to-frame coherence than the full model, supporting the specific contribution of flow-based realization beyond the broader external comparisons. We additionally conduct a paired blinded human ablation under RCC and SCC, conditioning the full model and CMF w/o FMR on the same content frame. Across 25 paired sequences per setting, FMR improved expert ratings by $+1.52\pm1.83$ (RCC) and $+1.64\pm1.75$ (SCC; mean paired difference$\pm$SD), further supporting its contribution to clinically perceived realism.

\subsection{Downstream utility for semi-supervised vessel segmentation}

Next, we tested whether fully synthetic sequences could support downstream vessel segmentation on the public DIAS benchmark~\cite{dias}. We compared a teacher-only setting with semi-supervised training using either real or synthetic unlabeled sequences on $N=1,3,$ and $10$ labeled training sequences. To isolate the effect of the unlabeled data source, we kept the labeled data, the teacher model, and the student training protocol unchanged and replaced only the real unlabeled sequences with SCC-generated sequences. All these downstream experiments used images at $256\times256$ resolution.
%

%


\begin{table}[t]
\centering
\caption{Downstream semi-supervised vessel segmentation on DIAS. We report the Dice similarity coefficient (DSC, mean $\pm$ std over 5 independent seeds) under different numbers of labeled sequences $N$. Synthetic sequences are used as a replacement for real unlabeled DSA sequences.}
\setlength{\tabcolsep}{5pt}
\begin{tabular}{c l c}
\hline
Labeled $N$ & Training setting & DSC ($\uparrow$) \\
\hline
1  & Teacher only & 0.6273 $\pm$ 0.0107 \\
1  & + Real unlabeled & 0.6321 $\pm$ 0.0081 \\
1  & + Synthetic unlabeled & 0.6253 $\pm$ 0.0092 \\
\hline
3  & Teacher only & 0.7653 $\pm$ 0.0046 \\
3  & + Real unlabeled & 0.7701 $\pm$ 0.0091 \\
3  & + Synthetic unlabeled & 0.7708 $\pm$ 0.0053 \\
\hline
10 & Teacher only & 0.7880 $\pm$ 0.0081 \\
10 & + Real unlabeled & 0.8027 $\pm$ 0.0048 \\
10 & + Synthetic unlabeled & 0.8021 $\pm$ 0.0091 \\
\hline
\end{tabular}
\label{table:dias}
\end{table}


\textbf{Table~\ref{table:dias}} reports results over 5 independent seeds for the teacher-only setting, the original DIAS semi-supervised setting using real unlabeled sequences, and our synthetic-unlabeled replacement setting. Representative teacher-confidence maps and pseudo-labels for all label regimes are provided in \textbf{Supplementary Figure~S1}. For $N=3$ and $N=10$, synthetic unlabeled data provided a semi-supervised training benefit closely matching that of real unlabeled data across repeated runs, while the small differences should not be interpreted as meaningful superiority of either source.

In the extreme low-label regime ($N=1$), synthetic unlabeled data did not improve over the teacher-only setting, whereas real unlabeled data yielded a small gain. This suggests that the benefit of synthetic unlabeled data is less reliable when the teacher is trained from only one labeled sequence.

Overall, the experiments show that fully synthetic DSA sequences can serve as effective unlabeled training data on the independent public DIAS dataset, providing evidence of downstream utility beyond our own dataset.


\section{Discussion} 

We demonstrated the feasibility of fully synthetic temporal cerebral DSA generation using a flow-aware latent diffusion framework. By separating shared vascular content from temporal variation, the model generated sequences with evolving contrast appearance. Both quantitative evaluation and blinded qualitative expert assessment supported the feasibility of the approach, while experiments on the independent public DIAS dataset demonstrated its potential as a source of supplementary training data for vessel segmentation and various downstream training tasks.

The results supported modeling temporal DSA in a way that reflected its relatively stable vascular anatomy and changing contrast appearance. Content--motion approaches such as CMD~\cite{yu2024efficient} provided a basis for separating these components. Our framework additionally tied temporal generation to the shared anatomical representation through flow-based deformation, rather than reconstructing each frame directly from a generated motion representation. The internal quantitative and paired expert ablations supported the contribution of this realization step beyond content--motion separation alone. The spatial coherence of the learned deformation fields and their correspondence with regions of temporal intensity change further suggested that the representation captured spatially organized temporal variation. These findings supported the design for sequence synthesis, while the learned fields should not be interpreted as physically calibrated measurements of blood flow.

The qualitative review by a neuroradiologist further suggested that RCC generation could retain clinically relevant local features present in the conditioning image, including pathological and interventional findings (Figure~\ref{fig:pathology}). This observation complemented the overall realism assessment by examining whether focal features remained identifiable during temporal generation. It was also consistent with the use of a shared content representation to retain spatial structure while modeling temporal variation. The evidence concerned preservation under real-image conditioning; whether comparable findings can be generated reliably under SCC remains to be established.

The DIAS ~\cite{dias} experiments placed synthetic temporal DSA within a broader effort to evaluate medical image synthesis through its contribution to model training. Sch\"utte et al. examined conditions under which models trained on synthetic medical images approached the performance of models trained on real images~\cite{dumont2021overcoming}, while DiffGuard evaluated synthetic CT data for segmentation and classification, including external testing~\cite{zhou2024privacy}. Our study extended this evaluation to temporal angiographic sequences used as an additional unlabeled resource alongside a fixed set of labeled examples. Similar segmentation performance with real and synthetic additional data in the three- and ten-label settings supported this use, whereas the absence of benefit in the one-label setting indicated that synthetic data were not uniformly useful across supervision levels. This pattern suggested that their value depended on the learning conditions rather than their availability alone. RoentMod further illustrated how synthetic images could contribute to model development by identifying and mitigating shortcuts in chest X-ray interpretation~\cite{cooke2026roentmod}. Our experiments addressed the complementary question of whether synthetic sequences could supply useful additional training data.

The potential value of temporal DSA also extended beyond binary vessel segmentation. A proposed segmentation network, coined CAVE, combined spatial vascular features with temporal contrast characteristics to distinguish arteries from veins~\cite{su2024cave}, demonstrating the relevance of temporal information to vascular interpretation. Other studies used DSA for automated reperfusion assessment through thrombolysis in cerebral infarction (TICI) scoring~\cite{nielsen2021deep,su2021autotici}, connecting angiographic analysis to the evaluation of endovascular treatment. Synthetic sequences could provide pretraining resources for such models by expanding the examples available for learning vascular appearance and temporal features before task-specific training on annotated clinical data.

A second potential use concerned the development of image reconstruction methods for acquisition strategies involving fewer frames. Abumoussa et al. investigated temporal interpolation of reduced-frame-rate cerebral angiography for vasospasm assessment~\cite{abumoussa2024synthetic}, while Zhao et al. evaluated generative low-dose DSA in a randomized controlled trial~\cite{zhao2026generative}. These studies established the clinical context to recover temporal information while reducing radiation exposure. Complete synthetic sequences could supply paired examples for reconstruction by retaining selected frames as inputs and using the remaining frames as targets.

The scarcity of public angiographic datasets was identified as a barrier to reproducible evaluation and benchmarking in a recent systematic review~\cite{Xu2026}. Sharing synthetic temporal sequences could broaden access to training resources and allow downstream methods to be compared using a common source of additional data. To support reproducibility and further research, we deposited the synthetic RCC and SCC sequences used in the expert evaluation, the RCC sequences illustrating pathological and interventional features, and the synthetic sequences used in the DIAS experiments into Zenodo as a dataset~\cite {xu2026syntheticdsa}.

This study had several limitations. The model was developed using single-center, single-vendor data from an adult cohort (18–91 years), and generation quality was not systematically evaluated across age groups or pathology categories. The experiments used eight-frame sequences at $256\times256$ resolution to accommodate LDM or compute constraints; longer sequences, higher spatial resolution, and their computational requirements were not systematically evaluated. Generation was conditioned on a reference image, without text- or report-based control over clinical content. The evaluation of pathological and interventional feature preservation (i.e. catheters, devices, coils, clips) was qualitatively evaluated by one expert neuroradiologist, without quantitative evaluation of lesion morphology or device geometry. Downstream utility was evaluated within a semi-supervised vessel segmentation pipeline. Further work could broaden clinical and acquisition coverage and investigate alternative generative backbones and clinically informed conditioning.

In conclusion, we developed a flow-aware latent diffusion framework for fully synthetic temporal cerebral DSA generation. The findings supported the feasibility of generating temporal angiographic training data and demonstrated downstream segmentation utility under the evaluated learning conditions. This approach could expand training resources for angiographic model development and reduce the amount of real data required.

\section{Methods}

\begin{figure}[t]
\centering
\includegraphics[width=\linewidth]{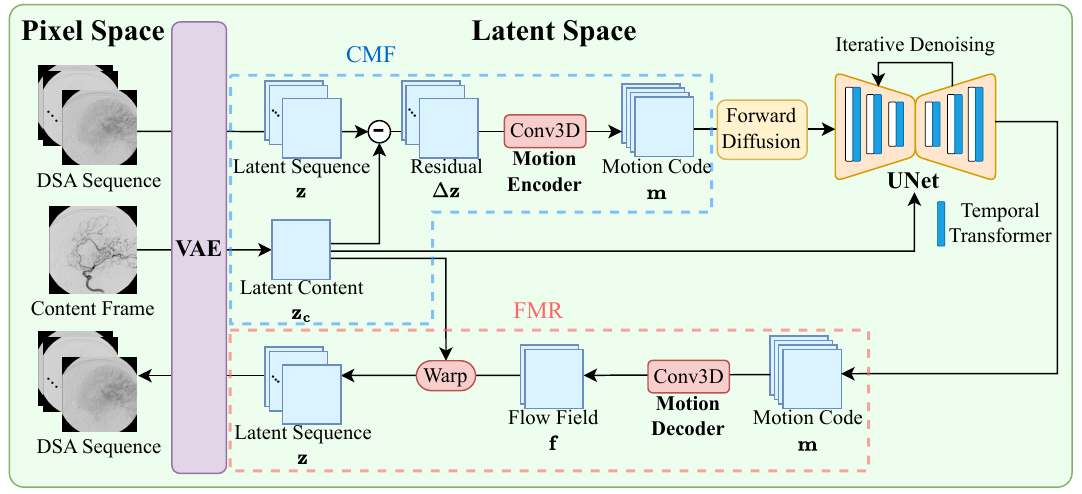}
\caption{Architecture of our flow-aware latent diffusion model for temporal DSA generation. CMF decomposes the VAE latent sequence into a content latent $\mathbf{z}_c$ and a motion code $\mathbf{m}$; a diffusion U-Net denoiser with a temporal transformer generates $\mathbf{m}$ conditioned on $\mathbf{z}_c$. FMR converts $\mathbf{m}$ to a flow field $\mathbf{f}$ and warps $\mathbf{z}_c$ to produce the latent sequence, which is decoded to DSA frames by the VAE.}
\label{fig:model}
\end{figure}

\subsection{Flow-aware latent diffusion framework}
We assume a dataset with grayscale DSA sequences and let $\mathbf{x}\in\mathbb{R}^{B\times 1\times T\times H\times W}$ be a data batch of size $B$, sequence length $T$, and image resolution $(H, W)$. Following latent diffusion models (LDMs)~\cite{rombach2022high}, we first encode each frame into a latent representation using a VAE applied frame-wise: $\mathbf{z}=\mathcal{E}(\mathbf{x})\in\mathbb{R}^{B\times C\times T\times h\times w}$, where $\mathcal{E}$ and $\mathcal{D}$ denote the VAE encoder and decoder, $(h,w)$ is the latent resolution, and $C$ is the latent channel dimension.

As a reference temporal backbone, we use a temporal LDM, where temporal transformer modules are inserted into the diffusion U-Net to enable cross-frame communication. Unlike the original AnimateDiff framework, which adapts a pretrained Stable Diffusion model, our backbone is trained from scratch on DSA data because no large-scale pretrained angiographic diffusion backbone is available. A straightforward baseline is therefore to use this temporal LDM to directly generate the full latent sequence $\mathbf{z}$.

However, temporal DSA has a specific structure: vascular anatomy is largely static, while temporal variation is dominated by contrast agent propagation. Instead of directly generating the full latent video, we introduce a flow-aware framework on top of this temporal backbone. Specifically, a \textbf{Content-motion factorization (CMF)} decomposes $\mathbf{z}$ into a static anatomical content latent $\mathbf{z}_c$ and a compact motion code $\mathbf{m}$ that represents dynamic contrast evolution. A content-conditioned diffusion model then generates $\mathbf{m}$ conditioned on $\mathbf{z}_c$, allowing temporal synthesis to be guided by an anatomical content frame. A \textbf{Flow-based motion realization (FMR)} further decodes $\mathbf{m}$ into a dense latent-space flow field $\mathbf{f}$ and warps $\mathbf{z}_c$ via differentiable resampling to synthesize the full latent sequence. At inference time, $\mathbf{z}_c$ can be extracted from either a real DSA frame or a synthetic single-frame DSA sample, enabling both real-content conditioned generation and fully synthetic temporal DSA synthesis in an end-to-end manner. \textbf{Figure~\ref{fig:model}} provides an overview of the proposed framework.

\subsection{Content--Motion Factorization and Motion Diffusion (CMF)}
\label{sec:motionldm}

We model temporal DSA dynamics in the VAE latent space by factorizing each sequence into a static latent content and a compact motion code. This design encourages anatomical consistency across frames and allows the diffusion model to focus on contrast-driven temporal evolution.

\subsubsection{Latent Factorization}
Given a latent sequence $\mathbf{z}\in\mathbb{R}^{B\times C\times T\times h\times w}$ encoded from $\mathbf{x}$, we extract a representative latent content $\mathbf{z}_c\in\mathbb{R}^{B\times C\times 1\times h\times w}$ and replicate it along time $T$. We then define residual dynamics as $\Delta\mathbf{z}=\mathbf{z}-\mathrm{repeat}(\mathbf{z}_c)$. A shallow 3D convolutional motion encoder $\mathcal{M}_{\mathrm{enc}}$ compresses $\Delta\mathbf{z}$ into a compact motion code $\mathbf{m}=\mathcal{M}_{\mathrm{enc}}(\Delta\mathbf{z})\in\mathbb{R}^{B\times P\times T\times \tilde{h}\times \tilde{w}}$, which serves as the target of our motion diffusion model, where $P$ denotes the motion-code channel dimension and $(\tilde{h},\tilde{w})$ the spatial resolution of the motion code.

\subsubsection{Content-Conditioned Motion Diffusion}
We learn the conditional distribution of motion codes $p_\theta(\mathbf{m}\mid\mathbf{z}_c)$ using a standard diffusion process. Let $\mathbf{m}_t$ denote the noisy motion code at diffusion step $t$ and $\boldsymbol{\epsilon}_\theta$ be a U-Net denoiser that predicts the added noise. We condition the denoiser on $\mathbf{z}_c$ by channel-wise concatenation at the U-Net input, yielding a simple and effective anatomical guidance mechanism. The model is trained using a noise-prediction objective
\begin{equation}
\mathcal{L}_{\mathrm{diff}}=
\mathbb{E}_{t,\boldsymbol{\epsilon}}
\left\|
\boldsymbol{\epsilon}-\boldsymbol{\epsilon}_\theta(\mathbf{m}_t,t\mid\mathbf{z}_c)
\right\|_2^2.
\label{eq:diff}
\end{equation}
During training, the latent content $\mathbf{z}_c$ is extracted from each real DSA sequence by selecting a mid-sequence frame: we uniformly sample one of the two central frames, which typically corresponds to peak contrast opacification and thus provides the most informative anatomical reference. At inference time, $\mathbf{z}_c$ can be obtained either from a real DSA frame or from a pretrained single-frame DSA generator~\cite{xu2026semanticallyconditioneddiffusionmodels}, enabling fully synthetic generation of temporal DSA sequences from scratch.

\subsubsection{Temporal Transformer in the Denoiser}
Since $\mathbf{m}$ is a temporal representation, the diffusion U-Net is augmented with temporal transformer modules following the architectural design of AnimateDiff~\cite{guo2023animatediff}. The modules operate along the frame dimension and are inserted into attention blocks at lower spatial resolutions, enabling cross-frame communication while retaining the convolutional spatial inductive bias of the U-Net. This temporal backbone is shared by both the AnimateDiff baseline and our full model; the difference is that our full model applies diffusion to the compact motion code $\mathbf{m}$ rather than directly to the full latent sequence.

\subsection{Flow-based Motion Realization (FMR)}
\label{sec:flowwarp}
Given a motion code $\mathbf{m}\in\mathbb{R}^{B\times P\times T\times \tilde{h}\times \tilde{w}}$ sampled from the content-conditioned diffusion model (Sec.~\ref{sec:motionldm}), we convert it into an explicit motion field and synthesize the full latent sequence by warping a static latent content as described in the following.

\subsubsection{Motion-to-Flow Decoding}
We first decode $\mathbf{m}$ into a dense latent-space flow field $\mathbf{f}=\mathcal{M}_{\mathrm{dec}}(\mathbf{m})\in\mathbb{R}^{B\times 2\times T\times h\times w}$, with a 3D convolutional motion decoder $\mathcal{M}_{\mathrm{dec}}$,
where the two channels correspond to horizontal and vertical displacements.
To stabilize training and constrain motion magnitude, we apply a bounded re-parameterization per frame:
\begin{equation}
\tilde{\mathbf{f}}_{t} = \alpha\,\tanh(\mathbf{f}_{t}), \quad t=1,\dots,T,
\label{eq:flow}
\end{equation}
where $\alpha>0$ controls the maximum displacement amplitude in latent-space.

\subsubsection{Warping-Based Sequence Synthesis}
For each time step $t$, we then synthesize the latent frame $\hat{\mathbf{z}}_{t}$ by sampling $\mathbf{z}_c$ at displaced coordinates determined by $\tilde{\mathbf{f}}_{t}$:
\begin{equation}
\hat{\mathbf{z}}_{t}(i,j)=\mathbf{z}_c\!\left(i+\tilde{v}_{t}(i,j),\,j+\tilde{u}_{t}(i,j)\right),
\end{equation}
where $\tilde{\mathbf{f}}_{t}=(\tilde{u}_{t},\tilde{v}_{t})$ and $(i,j)$ index spatial locations on the $h\times w$ latent grid.
Since the displaced coordinates are generally non-integer, we use standard bilinear interpolation as in spatial transformer networks~\cite{jaderberg2015spatial}.
Stacking all frames yields $\hat{\mathbf{z}}\in\mathbb{R}^{B\times C\times T\times h\times w}$, and the final sequence is obtained by decoding each frame with the VAE decoder $\mathcal{D}$, i.e., $\hat{\mathbf{x}}=\mathcal{D}(\hat{\mathbf{z}})$.

\subsection{Training Objective and Protocol}
Training proceeds in two stages following the standard LDM manner~\cite{rombach2022high}. In Stage 1, we train the VAE together with CMF and FMR for sequence reconstruction. Given a real DSA sequence $\mathbf{x}$, the encoder maps each frame to $\mathbf{z}$, CMF extracts $\mathbf{z}_c$ and $\mathbf{m}$, and FMR reconstructs $\hat{\mathbf{z}}$ by warping $\mathbf{z}_c$ with the decoded latent flow field $\mathbf{f}$. The reconstructed sequence is then obtained as $\hat{\mathbf{x}}=\mathcal{D}(\hat{\mathbf{z}})$.

The Stage~1 objective follows the standard autoencoding objective used in latent diffusion models:
\begin{equation}
\mathcal{L}_{\mathrm{stage1}}
=
\mathcal{L}_{\mathrm{pix}}(\mathbf{x},\hat{\mathbf{x}})
+
\lambda_{\mathrm{perc}}\mathcal{L}_{\mathrm{perc}}(\mathbf{x},\hat{\mathbf{x}})
+
\lambda_{\mathrm{KL}}\mathcal{L}_{\mathrm{KL}},
\label{eq:vae}
\end{equation}
where $\mathcal{L}_{\mathrm{pix}}$ is an $L_1$ pixel reconstruction loss, $\mathcal{L}_{\mathrm{perc}}$ is a perceptual reconstruction loss based on deep image features~\cite{zhang2018unreasonable}, and $\mathcal{L}_{\mathrm{KL}}$ imposes a slight KL penalty toward a standard normal distribution on the learned latent space, following the KL-regularized LDM autoencoder~\cite{rombach2022high}.

Notably, the flow field is never observed during training and receives no direct supervision. Instead, it emerges as a latent representation optimized solely through the sequence reconstruction objective in Eq.~\ref{eq:vae}. Unlike optical-flow-based approaches, we do not impose smoothness, cycle-consistency, or flow-magnitude regularization. In practice, the bounded parameterization in Eq.~\ref{eq:flow} together with the reconstruction objective was sufficient to learn stable latent-space deformations for temporal DSA synthesis.

In Stage 2, all Stage~1 parameters are frozen and the content-conditioned diffusion model is trained to generate motion codes using the noise-prediction objective in Eq.~\ref{eq:diff}. At inference, a content latent $\mathbf{z}_c$ is extracted from either a real DSA frame or a synthetic single-frame DSA sample, after which the diffusion model samples $\mathbf{m}$ and FMR realizes the full temporal sequence.

\subsection{Experimental Setup}
We trained and evaluated our model on the clinical DSA dataset with 9{,}642 sequences, collected under institutional review board approval. Examinations were acquired using a Siemens Healthineers Artis~Q biplane angiography system, the standard angiographic suite during the study period. Patients were assigned to disjoint training and validation sets to obtain an approximately 80:20 split of the sequences. No patient appeared in both sets. For each sequence, eight frames around the arterial phase were selected and resized to $256\times256$ resolution; the architecture itself is not restricted to this sequence length.

We used a VAE latent size of $3\times64\times64$ and represented motion with a compact code of size $8\times32\times32$. The 3-channel latent follows the standard LDM design, while the 8-channel motion code was chosen to balance temporal representation capacity and GPU memory.

The flow bound $\alpha=3$ in Eq.~\ref{eq:flow} constrains latent displacements during warping; sensitivity analysis showed that generation is not strongly sensitive to its exact value (\textbf{Supplementary Table~S2}).

For the two-stage training procedure described above, we used the Stage~1 objective in Eq.~\ref{eq:vae} with $\lambda_{\mathrm{perc}}=1$ and $\lambda_{\mathrm{KL}}=10^{-6}$, and optimized the model with AdamW using learning rate $2\cdot10^{-5}$ and batch size $B=2$ sequences of length $T=8$. In Stage~2, all Stage~1 components were frozen, and the content-conditioned motion diffusion model was trained on the resulting motion codes using $1{,}000$ diffusion steps. The diffusion model was optimized with AdamW using a learning rate of $5\cdot10^{-5}$ and a batch size of 12, and sampled with deterministic DDIM sampling~\cite{song2020ddim} at inference. All models were trained on a single NVIDIA A100 80 GB GPU (at the DBMI and UMM Data Integration Center [DIC]).

For the downstream experiment, we followed the DIAS semi-supervised vessel segmentation protocol~\cite{dias}, using the same segmentation model and teacher--student training procedure. A teacher was trained using $N\in\{1,3,10\}$ labeled training sequences and applied to real unlabeled sequences to generate pseudo vessel masks. A student was then trained using the labeled sequences and pseudo-labeled unlabeled sequences. In the synthetic-unlabeled setting, SCC-generated sequences replaced the real unlabeled sequences, while the labeled data, teacher model, and student training protocol were kept unchanged. We also evaluated the teacher-only setting. All downstream experiments used $256\times256$ images and were repeated over five independent random seeds.

\subsection{Quantitative Evaluation Protocol}
RCC evaluation used the same content-frame selection rule as training: one of the two central frames was selected uniformly at random. Generation used deterministic DDIM sampling~\cite{song2020ddim} for both RCC and SCC.

We assessed distribution-level quality using Fr\'echet Video Distance (FVD). Paired frame-level fidelity was evaluated using SSIM, PSNR, and LPIPS for RCC; these paired metrics were not applied to SCC because no corresponding real reference sequence was available. For both settings, tLPIPS compared the average perceptual change between consecutive frames in generated and real sequences~\cite{Chu2020,Yoon2022}.

For a sequence $\mathbf{x}$ of length $T$ with $t$-th frame $x_t$ and generated sequence $\hat{\mathbf{x}}$, we define the intra-sequence temporal change as $\ell(\mathbf{x})=\frac{1}{T-1}\sum_{t=2}^{T}\mathrm{LPIPS}(x_t,x_{t-1})$, and then report $\mathrm{tLPIPS}= |\mathbb{E}[\ell(\hat{\mathbf{x}})]-\mathbb{E}[\ell(\mathbf{x})]|$. Here, the two expectations are averages over the generated and real sequence sets, respectively, rather than paired sequence differences.

We further assess clinical realism via a blinded expert study with three domain experts (2 neuroradiologists, 1 neurosurgeon). We sampled 150 sequences in total, including 50 real, 50 RCC, and 50 SCC samples. Sequences were presented in random order and the raters were blinded to the source of each sample. Each sequence received a single overall realism score on a 1--10 Likert scale, with score 1 indicating unrealistic appearance and 10 indicating highly realistic DSA.

We additionally assessed the preservation of pathological and interventional features under RCC using validation samples. Candidate cases were identified from DICOM diagnostic descriptions. A neuroradiologist manually screened the corresponding images to select cases with visible findings and qualitatively assessed whether these features remained identifiable in the generated sequences. This assessment covered pre-treatment anatomy/pathology and post-treatment/interventional findings.

\subsection{Statistics and reproducibility}
For the three-group expert evaluation, ratings were averaged across the three experts for each sequence, yielding 50 sequence-level observations per group (real, RCC, and SCC). The three groups were independently sampled and were not paired. The 450 individual ratings were therefore not treated as independent observations. Precomputed summary rows were excluded from analysis, and all 150 evaluated sequences had complete ratings from all three experts. Scores were summarized using the mean and standard deviation and the median and interquartile range.

Because the outcomes were based on Likert ratings and the groups were independent, non-parametric tests were used. Overall group differences were assessed using a Kruskal--Wallis test, followed by two-sided Mann--Whitney $U$ tests for real versus RCC, real versus SCC, and RCC versus SCC. The Mann–Whitney tests used the asymptotic method with tie correction. The p-values from the three pairwise tests were adjusted using the Holm–Bonferroni procedure to control the family-wise error rate; adjusted p-values are denoted by $p^{*}$. Pairwise effect sizes were reported as Cliff's $\delta$, with positive values indicating higher ratings in the first-named group. The 95\% percentile confidence intervals were obtained by non-parametric bootstrap resampling of sequences independently within each group. Inter-rater reliability was assessed using a two-way random-effects, absolute-agreement intraclass correlation coefficient for the average of three raters, ICC(2,3), with a 95\% confidence interval. The complete pairwise results are provided in \textbf{Supplementary Table~S3}.

The paired blinded FMR ablation evaluation included 25 sequence pairs in each of the RCC and SCC settings. Each pair used the same conditioning content frame for the full model and the CMF w/o FMR ablation. Improvements were summarized as the mean and standard deviation of paired rating differences (full model minus ablation). Downstream segmentation performance was summarized as the mean and standard deviation of the Dice similarity coefficient (DSC) over five independent random seeds for each labeled-data setting ($N=1,3,10$).

\section*{Ethics approval and informed consent}
The clinical DSA data used in this study were acquired at the Department of Neuroradiology, Medical Faculty Mannheim, Heidelberg University and at the University Medical Center Mannheim (UMM). The study was approved by the Medical Ethics Commission II of Medical Faculty Mannheim, University of Heidelberg (approval numbers: 2017-825R-MA and 2017-828R-MA). The requirement for informed consent was waived due to the retrospective nature of the study. All procedures were conducted in accordance with the ethical standards of the institutional and national research committee and with the 1964 Declaration of Helsinki and its later amendments or comparable ethical standards.

\section*{Clinical trial registration}
Clinical trial: not applicable. This study is a retrospective analysis of existing clinical imaging data and does not constitute a clinical trial.

\section*{Code availability}
The code used to develop and evaluate the models in this study is publicly available at \url{https://github.com/philo1123/ldm-temp-dsa}

\section*{Data Availability}
All synthetic DSA images generated by the proposed diffusion model and used in the reader study are available on Zenodo under \url{https://doi.org/10.5281/zenodo.24057873}. 

\section*{Funding/Acknowledgements}
Q.X. and M.E.M. acknowledge funding from the German Federal Ministry of Research, Technology and Space (BMFTR) within the framework of the Medical Informatics Initiative (MII), Medical Informatics in Research and Care in University Medicine (MIRACUM), junior research group (Medical informatics for holistic disease models in personalized and preventive medicine; MIDorAI: 01ZZ2020). The funders had no role in study design, data collection, analysis, and interpretation, the decision to publish, or the preparation of the manuscript.

\section*{Author contributions}
Q.X., M.E.M. curated the data, Q.X. developed the models, performed the experiments, Q.X., A.B., D.R., M.E.M. analyzed the results, and drafted the manuscript. 
H.W., J.F., M.E.M. performed neuroradiological screening and clinical evaluation. A.B., D.R. and M.E.M. conceived the study, designed the experiments, supervised the methodological and clinical aspects of the work, wrote and critically revised the manuscript. All authors reviewed and approved the final version of the manuscript.

\section*{Conflict of Interest}
The authors declare no conflict of interest.

\section*{Permission to Reproduce Material}
Not applicable; all figures were created by the authors.

\bibliographystyle{ref/ieeenat_fullname}
\bibliography{ref/references}

\clearpage
\appendix
\section*{Supplementary Information}
\setcounter{section}{0}\setcounter{figure}{0}\setcounter{table}{0}\setcounter{equation}{0}
\renewcommand{\thesection}{S\arabic{section}}
\renewcommand{\thefigure}{S\arabic{figure}}
\renewcommand{\thetable}{S\arabic{table}}
\renewcommand{\theequation}{S\arabic{equation}}
\renewcommand{\theHsection}{S\arabic{section}}
\renewcommand{\theHfigure}{S\arabic{figure}}
\renewcommand{\theHtable}{S\arabic{table}}
\renewcommand{\theHequation}{S\arabic{equation}}
\section{Additional Analysis of Learned Latent Deformation Fields}

We further analyze the latent deformation fields predicted by FMR. All analyses use the bounded field $\tilde{\mathbf{f}}_{t} = \alpha\,\tanh(\mathbf{f}_{t})$ that is actually applied in latent-space warping. We evaluate three complementary properties: spatial smoothness, local deformation folding, and correspondence between the learned deformation and temporal changes in paired real DSA sequences.

\paragraph{Flow smoothness} Following standard deformation-field analysis~\cite{chen2025survey}, we quantify spatial smoothness using the spatial gradients of the applied latent deformation field. Let $\tilde{\mathbf f}_t(p)\in\mathbb{R}^2$ denote the two-dimensional deformation vector at spatial location $p\in\Omega$ for frame $t$, where $\Omega$ is the latent spatial domain and $t\in\{1,\ldots,T\}$. We define the normalized spatial gradient energy as

\begin{equation}
E_t=\frac{\mathbb{E}_{p\in\Omega}\!\left[\|\nabla\tilde{\mathbf f}_t(p)\|_F^2\right]}{\mathbb{E}_{p\in\Omega}\!\left[\|\tilde{\mathbf f}_t(p)\|_2^2\right]},
\end{equation}

where $\nabla\tilde{\mathbf f}_t(p)$ is the spatial Jacobian of the deformation field, $\|\cdot\|_F$ denotes the Frobenius norm, and $\mathbb{E}_{p\in\Omega}$ denotes spatial averaging. The normalization removes the overall deformation-amplitude scale, such that lower values indicate a spatially smoother field. As a reference, we randomly permute the spatial locations of each field while keeping each two-dimensional deformation vector intact, thereby preserving the same deformation vectors while removing their spatial organization. The learned fields achieve $E=0.207$ (95\% CI: $[0.201,0.214]$), compared with $0.605$ ($[0.587,0.625]$) after spatial shuffling, corresponding to a 65.7\% reduction and demonstrating substantially stronger spatial coherence.

\paragraph{Deformation folding} We further assess geometric regularity using standard Jacobian-determinant analysis~\cite{chen2025survey}. Let $\phi_t:\Omega\rightarrow\Omega$ denote the spatial transformation induced by the latent deformation field for frame $t$. Local geometric behavior is characterized by the Jacobian determinant

\begin{equation}
J_t(p)=\det\!\left(\nabla\phi_t(p)\right),
\end{equation}

where $\nabla\phi_t(p)$ is the Jacobian matrix of the transformation at spatial location $p$. Non-positive values, $J_t(p)\leq0$, indicate local deformation folding. Across all evaluated fields, the non-positive-Jacobian rate was 0.00\%, indicating no detected local folding.

\paragraph{Correspondence to real contrast dynamics} We next test whether regions with stronger learned latent deformation also undergo stronger temporal changes in the corresponding real DSA. For each RCC sequence and its corresponding real DSA sequence, we define

\begin{equation}
M_t(p)=\|\tilde{\mathbf f}_t(p)\|_2,\qquad D_t(p)=|x_t^{\mathrm{real}}(p)-x_c^{\mathrm{real}}(p)|,
\end{equation}

where $M_t(p)$ is the deformation magnitude at spatial location $p$ for frame $t$, $x_t^{\mathrm{real}}(p)$ is the intensity at the corresponding location in the real DSA frame, $x_c^{\mathrm{real}}(p)$ is the intensity in its real content frame, and $D_t(p)$ therefore measures the observed frame-to-content temporal change. The deformation-magnitude map is resized to the image resolution before comparison, while $D_t$ is computed exclusively from paired real frames and does not use generated images. Let $H_t\subset\Omega$ denote the 20\% of spatial locations with the highest deformation magnitude. We quantify the enrichment of real temporal change within these regions as

\begin{equation}
R_t=\frac{\mathbb{E}_{p\in H_t}[D_t(p)]}{\mathbb{E}_{p\notin H_t}[D_t(p)]}.
\end{equation}

Thus, $R_t>1$ indicates that high-deformation regions undergo larger temporal changes in the corresponding real DSA. Averaged at the sequence level over 100 paired sequences, the mean enrichment was 1.51$\times$ (95\% CI: $[1.44,1.58]$), with 97/100 sequences exhibiting $R>1$. The result remained consistent when defining high-deformation regions using top-10\%, top-20\%, or top-30\% thresholds (\textbf{Table~\ref{tab:flow_contrast_threshold}}).

\begin{table}[t]
\centering
\caption{Robustness of the correspondence between high-flow regions and real temporal DSA changes across different percentile thresholds.}
\label{tab:flow_contrast_threshold}
\begin{tabular}{lccc}
\toprule
High-flow region & Enrichment & 95\% CI & Sequences $>1$ \\
\midrule
Top 10\% & 1.65$\times$ & [1.57, 1.74] & 99/100 \\
Top 20\% & 1.51$\times$ & [1.44, 1.58] & 97/100 \\
Top 30\% & 1.42$\times$ & [1.36, 1.48] & 96/100 \\
\bottomrule
\end{tabular}
\end{table}

Seven non-content frames with spatially constant real-change maps yielded undefined enrichment ratios and were excluded, leaving 693 valid non-content frames while retaining all 100 sequences. For all reported confidence intervals, statistics were first aggregated within each sequence and 95\% CIs were obtained using 10,000 percentile-bootstrap resamples over the 100 sequence-level observations; frames and pixels were not treated as independent samples.

\paragraph{Sensitivity to the deformation bound $\alpha$} We performed a controlled inference-time sensitivity analysis over $\alpha\in\{1,2,3,4\}$ using 100 SCC sequences, with $\alpha=3$ corresponding to the default model. For each sequence, the synthetic content, sampled motion representation, decoded raw flow, and residual were held fixed, such that only the deformation bound in $\tilde{\mathbf f}_t=\alpha\tanh(\mathbf f_t)$ was varied. Temporal variation was quantified by the mean absolute difference between consecutive frames,
\begin{equation}
L_{\mathrm{temp}}=\frac{1}{T-1}\sum_{t=2}^{T}\mathbb{E}_{p\in\Omega}\left[|x_t(p)-x_{t-1}(p)|\right],
\end{equation}
where $T$ is the sequence length, $t$ denotes the frame index, $p$ is a spatial location in the image domain $\Omega$, and $x_t(p)$ denotes its intensity at frame $t$. Increasing $\alpha$ produced a small but systematic increase in temporal variation: $L_{\mathrm{temp}}$ increased monotonically from $\alpha=1$ to $4$ in 87/100 sequences, and all adjacent paired bootstrap 95\% CIs were above zero. Despite this systematic amplitude change, the spatial-temporal pattern of consecutive-frame differences remained highly consistent with the default $\alpha=3$ output (correlation $0.997$--$0.998$). \textbf{Table~\ref{tab:alpha_sensitivity}} summarizes the relative temporal variation and temporal-difference correlation across the tested values of $\alpha$. Thus, $\alpha$ has the intended effect of smoothly modulating deformation realization, while generation is not strongly sensitive to its exact value within the tested range.

\begin{table}[t]
\centering
\caption{Inference-time sensitivity to the deformation bound $\alpha$ over 100 SCC sequences. Relative temporal variation and temporal-difference correlation are reported against the default $\alpha=3$.}
\label{tab:alpha_sensitivity}
\begin{tabular}{ccc}
\toprule
$\alpha$ & $\Delta L_{\mathrm{temp}}$ & Temporal correlation \\
\midrule
1 & $-1.09\%$ & 0.997 \\
2 & $-0.56\%$ & 0.998 \\
3 & $0.00\%$ & 1.000 \\
4 & $+0.59\%$ & 0.998 \\
\bottomrule
\end{tabular}
\end{table}

\section{Additional Downstream Analysis}

\begin{figure}[t]
\centering
\includegraphics[width=0.85\linewidth]{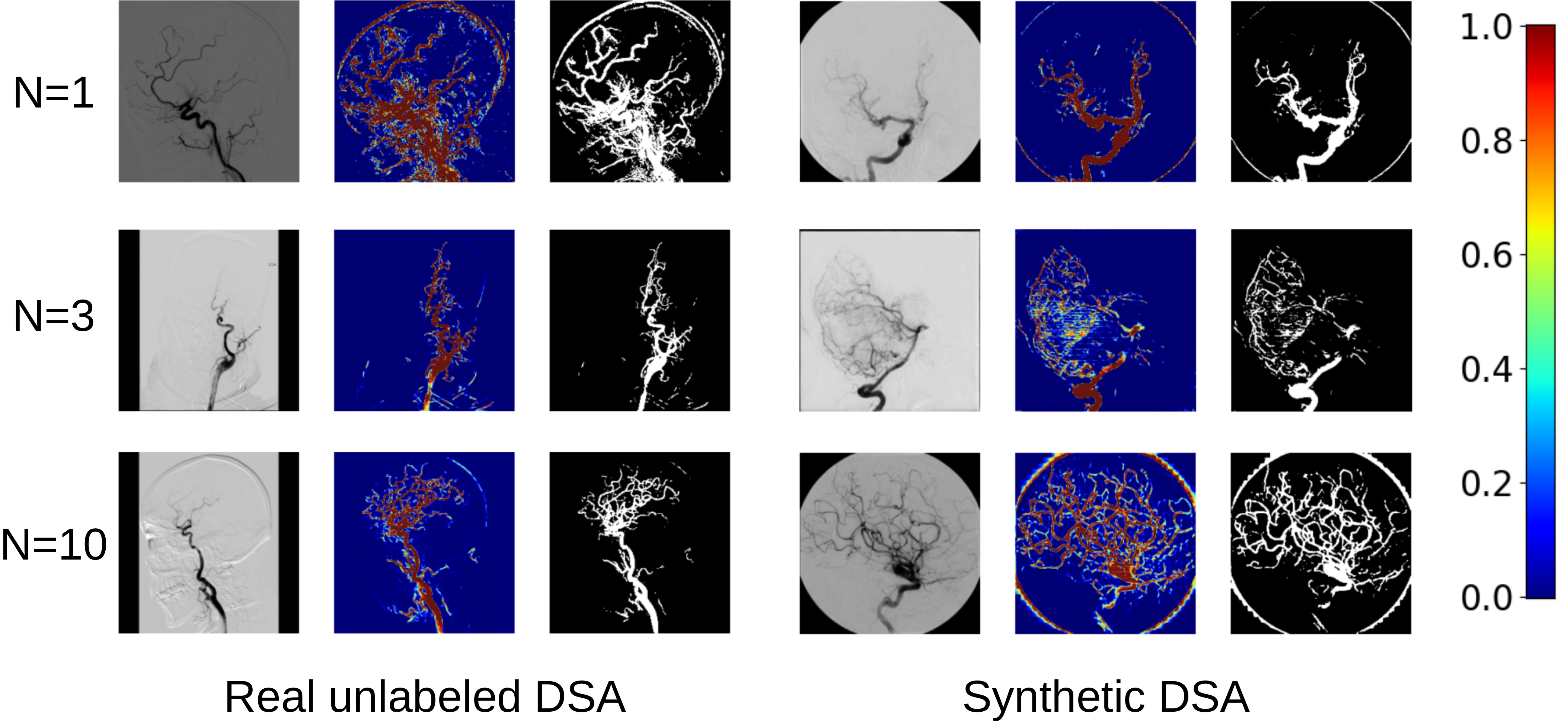}
\caption{Teacher confidence and pseudo-label quality on DIAS for \(N=1,3,10\) labeled sequences. For each setting, representative real unlabeled (left) and synthetic DSA (right) are shown with the corresponding teacher-confidence map (0--1) and pseudo-label.}
\label{fig:supp_dias}
\end{figure}

\paragraph{Teacher confidence and pseudo-label quality}
We visualize representative teacher predictions, confidence maps, and resulting pseudo-labels on DIAS to examine the downstream segmentation behavior. As shown in \textbf{Figure~\ref{fig:supp_dias}}, the teacher produces spatially localized high-confidence vessel predictions, yielding pseudo-labels that preserve the major vascular structures.

\section{Additional Expert-Rating Results}
The statistical procedures are described in the main manuscript under Statistics and reproducibility. Across 50 sequence-level observations per group, ratings differed overall among Real, RCC, and SCC (Kruskal--Wallis $H(2)=30.696$, $p=2.16\times10^{-7}$). Holm-adjusted two-sided Mann--Whitney $U$ comparisons showed higher ratings for Real than RCC ($p=3.80\times10^{-5}$) and SCC ($p=5.26\times10^{-7}$). No statistically significant difference was detected between RCC and SCC ($p=0.562$). \textbf{Table~\ref{tab:expert_statistics}} reports the pairwise results and effect sizes.

\begin{table}[t]
\centering
\caption{Pairwise expert-rating comparisons. \(p\)-values are Holm-adjusted; 95\% CIs are sequence-level bootstrap intervals for Cliff's \(\delta\).}
\label{tab:expert_statistics}
\begin{tabular}{lccc}
\toprule
Comparison & \(p\) & Cliff's \(\delta\) & 95\% CI \\
\midrule
Real vs. RCC & \(3.80\times10^{-5}\) & 0.496 & [0.297, 0.680] \\
Real vs. SCC & \(5.26\times10^{-7}\) & 0.606 & [0.427, 0.763] \\
RCC vs. SCC & 0.562 & 0.068 & [-0.160, 0.295] \\
\bottomrule
\end{tabular}
\end{table}

\section{Additional Qualitative Results}

\begin{figure}[t]
\centering
\includegraphics[width=\linewidth]{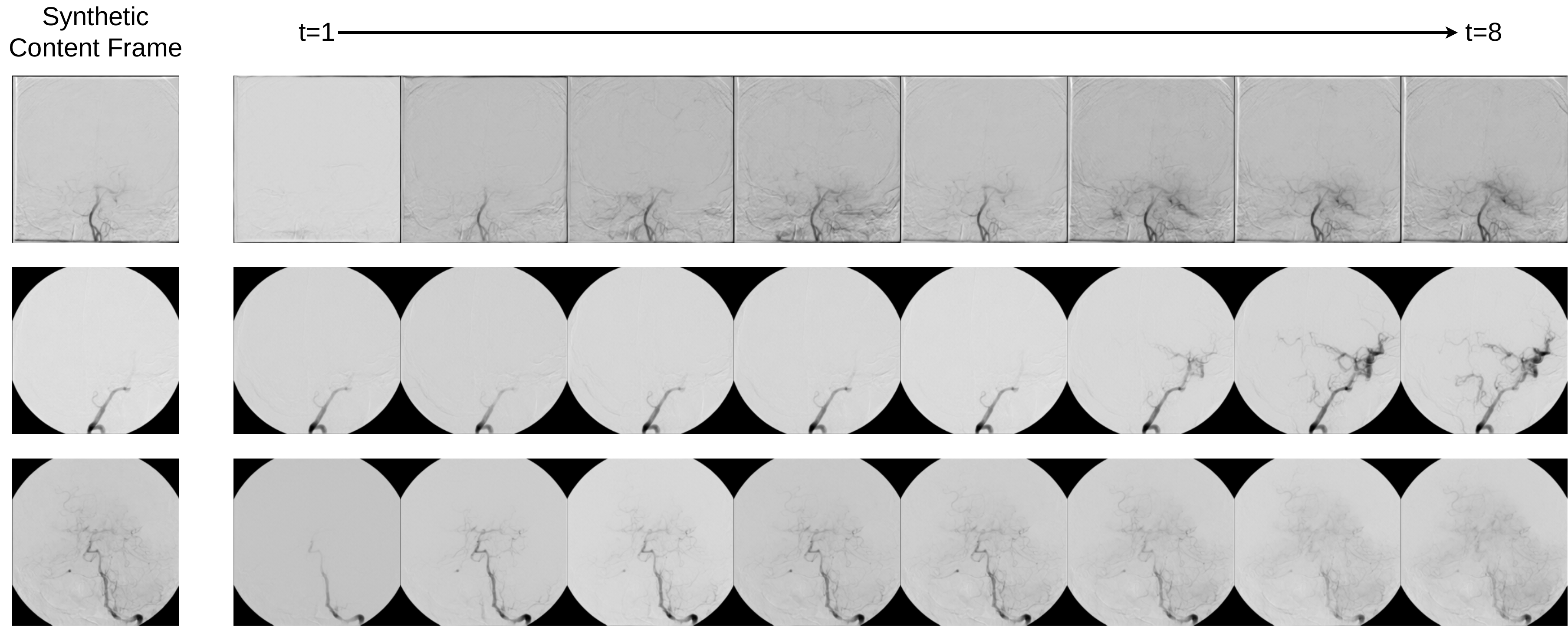}
\caption{Expert-identified low-quality SCC examples. Shown are the three lowest-rated SCC sequences in the expert study. In each case, the synthetic content frame contains weak or incomplete arterial vasculature, limiting the anatomical information available for subsequent temporal realization. Each row shows the synthetic content frame followed by the generated sequence from $t=1$ to $t=8$.}
\label{fig:supp_scc_fail}
\end{figure}

\begin{figure}[t]
\centering
\includegraphics[width=\linewidth]{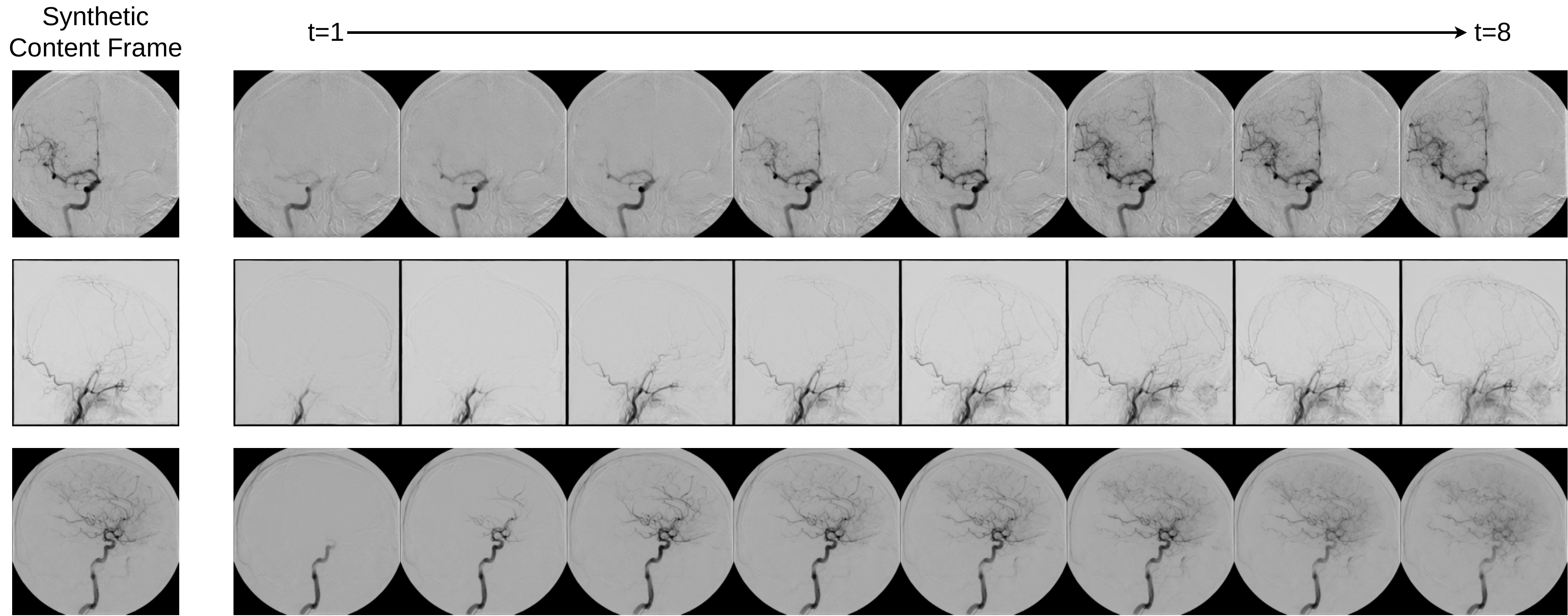}
\caption{Additional successful SCC examples across diverse projection conditions. Each row shows a synthetic content frame followed by the generated sequence from $t=1$ to $t=8$, illustrating coherent temporal contrast evolution across different vascular appearances and views.}
\label{fig:supp_scc_good}
\end{figure}

We complement the quantitative evaluation with expert-identified low-quality cases and additional successful SCC generations. \textbf{Figure~\ref{fig:supp_scc_fail}} shows the three lowest-rated SCC sequences from the expert study. These cases consistently exhibit weak or incomplete arterial vasculature already in the synthetic content frame, limiting the anatomical information available to the subsequent temporal realization stage. \textbf{Figure~\ref{fig:supp_scc_good}} provides additional successful SCC sequences across diverse projection conditions, demonstrating coherent temporal contrast evolution across different vascular appearances and views.

\begin{figure}[t]
\centering
\includegraphics[width=0.85\linewidth]{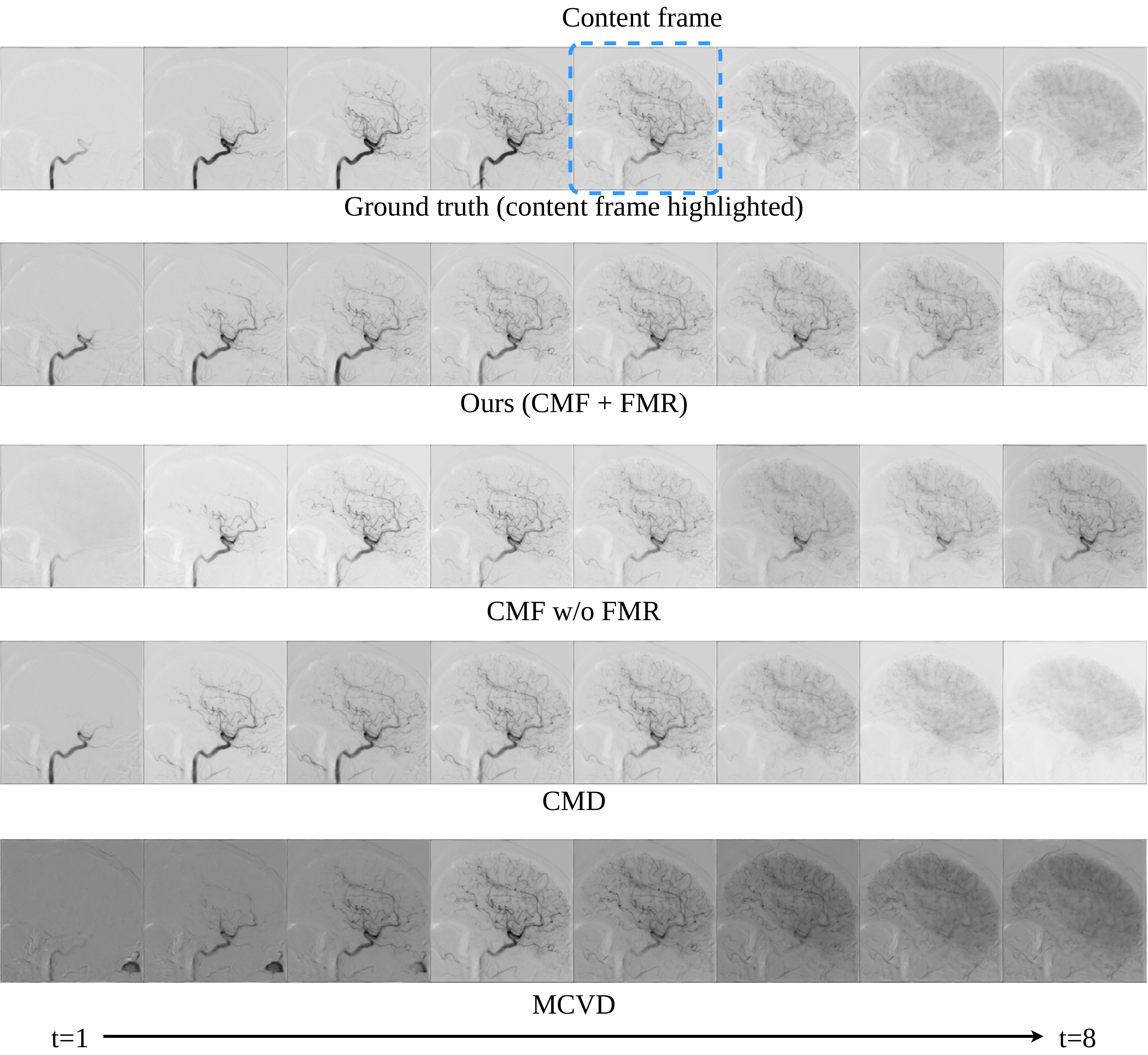}
\caption{Additional qualitative comparison under the RCC setting. All methods use the same content frame. In addition to our full model, we show the CMF w/o FMR ablation and the published CMD and MCVD baselines. Left-to-right: $t=1\rightarrow t=8$.}
\label{fig:supp_baselines}
\end{figure}

\textbf{Figure~\ref{fig:supp_baselines}} shows the CMF w/o FMR ablation together with the published CMD and MCVD baselines under the same RCC setting; the corresponding quantitative comparison is reported in the main paper.

\end{document}